\documentclass[11pt,a4paper]{article}
\usepackage[T1]{fontenc}
\usepackage[utf8]{inputenc}
\usepackage{lmodern,microtype}
\usepackage[margin=23mm]{geometry}
\usepackage{amsmath,amssymb,mathtools,amsthm}
\usepackage{graphicx,booktabs,array,tabularx}
\usepackage[font=small,labelfont=bf]{caption}
\usepackage[round,authoryear]{natbib}
\usepackage{xcolor}
\usepackage{float}
\usepackage{fontawesome5}
\usepackage{booktabs}
\definecolor{ink}{HTML}{283433}
\definecolor{teal}{HTML}{347F74}
\usepackage[colorlinks=true,linkcolor=ink,citecolor=teal,urlcolor=teal]{hyperref}
\usepackage[section]{placeins}
\usepackage{enumitem}
\numberwithin{equation}{section}
\usepackage{xcolor}
\usepackage{listings}
\usepackage[skins,breakable]{tcolorbox}

\definecolor{cppPaper}{HTML}{F5F8FD}
\definecolor{cppInk}{HTML}{2F3D52}
\definecolor{cppKeyword}{HTML}{0079B3}
\definecolor{cppType}{HTML}{AD5925}
\definecolor{cppString}{HTML}{B84932}
\definecolor{cppComment}{HTML}{60748C}

\lstdefinestyle{cpp}{
    language=C++,
    basicstyle=\small\ttfamily\color{cppInk},
    keywordstyle=\bfseries\color{cppKeyword},
    morekeywords=[2]{u8,u32,u64,i32,f32,f64,I32,F64,complex64,Matrix,DataLoader},
    keywordstyle=[2]\bfseries\color{cppType},
    stringstyle=\color{cppString},
    commentstyle=\itshape\color{cppComment},
    backgroundcolor={},
    frame=none,
    xleftmargin=0pt,
    xrightmargin=0pt,
    aboveskip=0pt,
    belowskip=0pt,
    columns=fullflexible,
    keepspaces=true,
    showstringspaces=false,
    breaklines=true,
    tabsize=4,
    captionpos=t
}

\tcolorboxenvironment{lstlisting}{
    enhanced,
    breakable,
    colback=cppPaper,
    colframe=cppPaper,
    boxrule=0pt,
    arc=6pt,
    outer arc=6pt,
    boxsep=0pt,
    left=7pt,
    right=7pt,
    top=7pt,
    bottom=7pt,
    left skip=8pt,
    right skip=8pt,
    before skip=10pt,
    after skip=10pt
}

\theoremstyle{plain}

\theoremstyle{remark}

\setlist{nosep,leftmargin=*}
\newcommand{\dd}{\mathrm{d}}
\newcommand{\E}{\mathbb{E}}

\graphicspath{{images/}}
\title{\bfseries Simple dynamic hedging in the\\
rough Heston model%
\thanks{This project was provided with computing HPC and
storage resources by GENCI at IDRIS thanks to the grant
2026-105773 on the supercomputer Jean Zay's CSL partition.}
\thanks{The authors gratefully acknowledge support from the
ILB Chair Artificial Intelligence and Quantitative Methods
for Finance at University Paris Dauphine-PSL.}%
}

\author{
\begin{tabular}{@{}c@{\qquad\qquad}c@{}}
Emmanuel Gnabeyeu%
&
Giulia Nuzzo%
\\[3pt]
{\small LPSM, Sorbonne Université}
&
{\small Sapienza Università di Roma}
\\[1.2em]
Mathieu Rosenbaum%
&
Saad Souilmi%
\\[3pt]
{\small Université Paris Dauphine-PSL}
&
{\small École Polytechnique}
\end{tabular}
}

\date{}
\hypersetup{
    pdftitle={Simple dynamic hedging in the rough Heston model},
    pdfauthor={Saad Souilmi, Mathieu Rosenbaum, Emmanuel Gnabeyeu, Giulia Nuzzo}
}
\begin{document}
\maketitle
\vspace{-1.5em}

\begin{abstract}
We explain that in the rough Heston model, dynamic hedging strategies are as easy to build as in conventional stochastic volatility models. Although the model is not Markovian, a combination of the stock and one liquid option is enough to eliminate all sources of risk. Compared to the traditional approach, hedging quantities are no longer obtained from standard Greeks but should be derived according to the rough volatility paradigm. We investigate in this setting the effect of time-discretization on hedging accuracy. We also show that frequent recalibration of a misspecified conventional stochastic volatility model can lead to significant hedging errors in a rough volatility market.
\end{abstract}

\section{Introduction}
The accurate hedging of derivative securities is a central problem in mathematical finance. In stochastic volatility models, the value of an option depends not only on the underlying asset price but also on the evolution of volatility. Consequently, hedging strategies based solely on the underlying asset are generally insufficient to eliminate all sources of risk. The construction of effective hedging portfolios therefore requires an appropriate description of volatility dynamics and reliable estimates of the sensitivities of option prices to the underlying risk factors.

The classical \cite{Heston1993} model provides a widely used framework for option pricing and hedging under stochastic volatility. Its Markovian structure allows European option prices to be represented as functions of the underlying asset price and the instantaneous variance. However, the empirical observation that implied and realized volatilities of financial assets exhibit sample paths significantly rougher than those captured by conventional diffusion models has fundamentally reshaped the modeling of asset price dynamics and fostered the development of rough volatility models. In particular, ~\cite{GatheralJaissonRosenbaum2014} documented 
the roughness of volatility, providing a foundation for models incorporating rough fractional-type kernels into volatility dynamics.
 Among the most prominent models is the rough Heston model introduced by~\cite{ElEuchRosenbaumCF,ElEuchRosenbaumHedge}, which extends the celebrated~\cite{Heston1993} framework while retaining a tractable characteristic-function representation.

The introduction of rough volatility raises important questions concerning the pricing and hedging of derivatives.
Unlike classical Heston, the rough Heston model is non-Markovian in the stock price and instantaneous variance, with option prices depending on the entire forward-variance curve, which incorporates information about the history of the volatility process.
Although this infinite-dimensional state dependence may appear to complicate the construction of replicating portfolios, the model retains two key structural properties: 
the same characteristic-function representation as in classical Heston, except that we now solve a fractional Riccati equation~\citep{ElEuchRosenbaumCF}, and the stochastic evolution of the forward-variance curve driven by a single Brownian motion. The former is compatible with
Fourier-based methods
and facilitates the computation of hedging sensitivities, supporting the development of several promising hedging approaches in the literature,
including dynamic replication~\cite{ElEuchRosenbaumHedge}, mean-variance hedging~\cite{Martins2023}, and more recently variance-optimal semi-static hedging~\cite{DiTellaKellerResselOngarato2026}.
The latter implies that the instantaneous exposure of the option price
to forward-variance fluctuations can be expressed through a single scalar quantity. This observation motivates the continuously rebalanced, self-financing stock-plus-option strategy considered in this paper. \citet{ElEuchRosenbaumHedge} show that a European option can be replicated in continuous time
by trading the stock and the forward-variance curve on which its price depends.
Trading the forward-variance curve directly is difficult in practice. Since a single Brownian
motion drives forward variance at every maturity, we can hedge the target's entire variance
exposure with one other option, provided it has nonzero sensitivity to that shock. We use the
stock to hedge the remaining spot risk.

While this construction provides a theoretical continuous-time replication strategy, its numerical implementation raises several questions. In practice, hedging portfolios are rebalanced at discrete times, and hedge coefficients must be computed using numerical pricing methods (e.g.,~\cite{Andersen2008,Gatheral2022}). Even under a correctly specified model, discrete trading introduces residual hedging errors. Understanding how these errors depend on the rebalancing frequency is therefore essential for assessing the practical effectiveness of the theoretical hedge.
A further issue is that of model misspecification. In practice, market participants often rely on tractable stochastic volatility models calibrated to observed option prices. The classical \cite{Heston1993} model is a natural candidate, given its analytical tractability and widespread use. However, an accurate calibration to option prices does not necessarily imply that the model reproduces the correct dynamic sensitivities. In particular, the Markovian volatility dynamics of classical Heston differ fundamentally from the history-dependent dynamics of rough Heston. This raises the question of whether a classical Heston model, even when frequently recalibrated to the prevailing option surface, can provide hedging performance comparable to that of a correctly specified rough volatility model.
In this paper, we investigate these questions through numerical hedging experiments in a rough Heston market, with particular attention to the numerical computation of hedging strategies, the impact of discrete rebalancing, and the consequences of model misspecification.

\medskip
\noindent {\sc \textbf{Main contributions.}} 
Our aim is to give practitioners a worked example of hedging a European call in the rough Heston model.
We use a six-month call as the target and a one-year call as the hedge option.
The strikes and maturities of both options are illustrative choices. We show how to size the stock and option holdings, rebalance positions and measure the resulting P\&L.
Market dynamics are simulated using the hybrid quadratic-exponential scheme~\cite{Gatheral2022}, while option prices and hedge coefficients are obtained from Fourier-based representations.
We chose five market configurations to illustrate how the stock-and-option hedge performs with
discrete rebalancing and how much additional hedging error can arise when classical Heston is used
to set the positions.

First, we study the effect of discrete rebalancing on the correctly specified rough Heston hedge in the five selected configurations. Within each market, we compare rebalancing frequencies on the same simulated paths while keeping the simulation grid fixed.
Second, we investigate the effect of using a classical Heston model to hedge options in a rough Heston market. To reproduce a realistic calibration-based approach, the classical Heston model is recalibrated daily to an option surface generated by the true rough Heston dynamics. Both the rough Heston and classical Heston strategies are evaluated on the same simulated paths, using identical rebalancing frequencies and common market prices.


Taken together, these results highlight two distinct aspects of hedging performance in rough volatility models. On the one hand, the residual error of the correctly specified strategy decreases substantially as trading becomes more frequent, illustrating the effectiveness of the continuous-time hedging construction. On the other hand, the persistent difference between the rough Heston and calibrated classical Heston strategies suggests that fitting the prevailing option surface does not necessarily ensure an accurate representation of the sensitivities governing subsequent price movements. The numerical results therefore emphasise the relevance of model dynamics, in addition to pricing accuracy, when evaluating hedging strategies.

\medskip
\noindent {\sc \textbf{Organization of the work.}} 
\noindent
The remainder of the paper is organised as follows. Section~\ref{sec:model} recalls the rough Heston model under a
risk-neutral measure and its forward-variance representation, presents the construction of the stock-plus-option replicating portfolio, and describes how the resulting hedging strategy can be combined with Fourier techniques.
Section~\ref{sec:numerics} presents the numerical framework and reports numerical results, including the simulation methodology and self-financing portfolio accounting, before investigating the effects of discrete rebalancing and model misspecification through Monte Carlo experiments.
Section~\ref{sec:conclusion} discusses the implications for hedging in practice.

\section{The rough Heston model and hedging}
\label{sec:model}

\subsection{Market dynamics}
The rough Heston model \citep{ElEuchGatheralRosenbaum2019} is an extension of the classic Heston model \citep{Heston1993}, that has been shown to emerge naturally as a consequence of microstructural origins of rough volatility \citet{JaissonRosenbaum2016}.

We work under the pricing measure $\mathbb{Q}$ and assume a zero interest rate.
We write $S_t$ for the stock price and $V_t$ for its instantaneous variance.
On the filtered probability space
$(\Omega,\mathcal{F},\mathbb{F}:=(\mathcal{F}_t)_{t\geq 0},\mathbb{Q})$,
let $Z$ and $W^\perp$ be independent standard Brownian motions.
Under the rough Heston model, the stock price and its variance satisfy

\begin{equation}\label{eq:RoughHeston} 
\begin{aligned}
\frac{\dd S_t}{S_t}&=\sqrt{V_t}
  \bigl(\rho\,dZ_t+\sqrt{1-\rho^2}\,dW_t^\perp\bigr),\\
V_t&=V_0+\int_0^t K_\alpha(t-s)\lambda(\theta-V_s)\,\dd s
       +\nu\int_0^t K_\alpha(t-s)\sqrt{V_s}\,\dd Z_s\\
K_\alpha(t)&=\frac{t^{\alpha-1}}{\Gamma(\alpha)},\qquad t>0.
\end{aligned}
\end{equation}
Here $V_0>0$ is the initial variance, $\lambda>0$ and $\theta>0$. The parameter
$\nu>0$ scales the variance shocks, and $\rho\in[-1,1]$ is the correlation
between the stock and variance shocks. In the kernel $K_\alpha$, $\Gamma$
denotes the gamma function. The parameter $\alpha\in(1/2,1)$ determines
the strength of the kernel's singularity at zero. The Hurst parameter is
$H=\alpha-\tfrac12\in(0,\tfrac12)$, with smaller $H$ giving rougher variance paths.
Setting $\alpha=1$ recovers the classical
Heston model.

\subsection{The hedging problem}
\label{sec:hedging-problem}
We assume that the risk-free interest rate is zero.
Let $f$ be a deterministic payoff function. The value at time $t$ of a European option
that pays $f(S_{T})$ at maturity $T\geq t$ is $\mathbb E^{\mathbb Q}[f(S_{T})\mid\mathcal F_t]$.

We seek to replicate a European contract $C$ with some deterministic payoff $f$ and expiry $T_C$, by trading the underlying stock and a second European contract $H$ with some (potentially different) deterministic payoff $g$ and expiry $T_H > T_C$. The values of these two contracts at time $t \leq T_C$ are 
$$ C_t = \mathbb E^{\mathbb Q}[f(S_{T_C})\mid\mathcal F_t], \qquad H_t = \mathbb E^{\mathbb Q}[g(S_{T_H})\mid\mathcal F_t]$$
Let $P_t$ be the value of our portfolio at time $t$ where it is composed of $q_t^S$ shares of the underlying at price $S_t$, $q_t^H$ shares of the contract $H$ at price $H_t$ and some potential cash holdings that we call $B_t$. A self financing portfolio verifies
\[
dP_t=q_t^S\,dS_t+q_t^H\,dH_t.
\]
We aim to adjust the holdings $q_t^S$ and $q_t^H$ across time so that starting from $P_0 = C_0$, the portfolio satisfies $P_t=C_t$ for all $0\leqslant t \leqslant T_C$. Thus delivering the desired payoff $f(S_{T_C})$ at maturity.

\subsubsection*{Hedge construction from one-factor stochastic volatility models to rough Heston}
We first illustrate the hedge construction in the classical Heston model \citep{Heston1993}.
The stock price and variance satisfy
\begin{equation}
\label{eq:classic-heston-dynamics}
\begin{aligned}
dS_t &= S_t\sqrt{V_t}
  \bigl(\rho\,dZ_t+\sqrt{1-\rho^2}\,dW_t^\perp\bigr),\\
dV_t &= \lambda(\theta-V_t)\,dt+\nu\sqrt{V_t}\,dZ_t.
\end{aligned}
\end{equation}
Owing to the Markovian nature of this process, the price of a European option depends only on the time
to maturity, the current stock price and the current variance. Thus, for every deterministic payoff $f$ there exists a deterministic mapping $\mathcal C^f$ such that :

$$\mathbb E^{\mathbb Q}[f(S_{T})\mid\mathcal F_t] = \mathcal C^f(T-t, S_t, V_t) \qquad 0\leqslant t\leqslant T$$

In what follows, we only write $\mathcal C$ without the $f$ superscript whenever the payoff is clearly inferrable. For the target option, we write
\[
C_t=\mathcal C(T_C-t,S_t,V_t),\qquad 0\leqslant t\leqslant T_C
\]
\[
H_t=\mathcal C(T_H-t,S_t,V_t),\qquad 0\leqslant t\leqslant T_C
\]
Applying Itô’s lemma to both option prices and using the zero-rate Heston pricing equation to cancel the drift terms gives
$$\begin{aligned}dC_t &= \partial_SC_t\,dS_t + \nu\sqrt{V_t}\partial_V C_t\,dZ_t\\
dH_t &= \partial_SH_t\,dS_t + \nu\sqrt{V_t}\partial_V H_t\,dZ_t\end{aligned}$$
Whenever $\partial_V H_t\neq0$, we can eliminate the common
variance driver $dZ_t$ between these two equations to obtain
\begin{equation}
\label{eq:classic-heston-hedge}
dC_t
=
\left(
\partial_S C_t
-\frac{\partial_V C_t}{\partial_V H_t}\partial_S H_t
\right)dS_t
+\frac{\partial_V C_t}{\partial_V H_t}\,dH_t
\end{equation}
Matching the coefficients of $dS_t$ and $dH_t$ with the self-financing condition
$dP_t=q_t^S\,dS_t+q_t^H\,dH_t$ gives the replicating positions
$$
q_t^H=\frac{\partial_V C_t}{\partial_V H_t},
\qquad
q_t^S=\partial_S C_t-q_t^H\partial_S H_t.
$$
In the rough Heston model, the power-law kernel $K_\alpha$ gives the variance process memory. The pair
$(S_t,V_t)$ is therefore insufficient to describe the pricing state. \citet{ElEuchRosenbaumCF,ElEuchRosenbaumHedge}
show that it suffices to consider the time to maturity, the current level of the underlying
and the forward-variance curve $\xi$
$$\mathbb E^{\mathbb Q}[f(S_{T})\mid\mathcal F_t] = \mathcal C^f(T-t, S_t, (\xi_t(u))_{u\geqslant t}) \qquad 0\leqslant t\leqslant T \qquad \xi_t(u)=\E[V_u\mid\mathcal F_t],\qquad u\geqslant t.$$
They also show that
\begin{equation}
\label{eq:rough_price_dynamic}
dC_t = \partial_S \mathcal C(T_C-t,S_t,\xi_t) dS_t
       + \partial_\xi \mathcal C(T_C-t,S_t,(\xi_t(u))_{u\geqslant t}) \cdot((d\xi_t(u))_{u > t})
\end{equation}
Where $\partial_\xi \mathcal C$ is the  Fréchet derivative of $\mathcal C$ with respect to the forward variance. We refer to \citet{ElEuchRosenbaumHedge} for more technical details.

\subsubsection*{Forward-variance dynamics}

We write the variance in the convenient form
$$
V_u=\xi_0(u)+\nu\int_0^u\kappa_{\alpha,\lambda}(u-s)\sqrt{V_s}\,dZ_s,
$$
where $\xi_0(u)$ is the initial forward variance and
$\kappa_{\alpha,\lambda}(r)=r^{\alpha-1}E_{\alpha,\alpha}(-\lambda r^\alpha)$ is the
Mittag--Leffler kernel. Appendix~\ref{app:forward-variance-representation} derives this representation from the variance equation \eqref{eq:RoughHeston}.
In particular, choosing $\theta=V_0$ gives the flat initial
curve $\xi_0(u)=V_0$. Now fix a future date $u$ and split the stochastic integral at $t$ to obtain
$$
V_u
={}\xi_0(u)
+\nu\int_0^t
\kappa_{\alpha,\lambda}(u-s)\sqrt{V_s}\,dZ_s +\nu\int_t^u
\kappa_{\alpha,\lambda}(u-s)\sqrt{V_s}\,dZ_s.
$$
For fixed $0\le t<u$, the integral from $t$ to $u$ has zero conditional expectation given $\mathcal F_t$. Consequently,
$$
\xi_t(u)
=
\xi_0(u)
+\nu\int_0^t
\kappa_{\alpha,\lambda}(u-s)\sqrt{V_s}\,dZ_s.
$$
For a fixed future date $u$, the dynamics in observation time are therefore
$$
d\xi_t(u)
=
\nu\sqrt{V_t}\,
\kappa_{\alpha,\lambda}(u-t)\,dZ_t,
\qquad t<u.
$$
The key observation for hedging is that every maturity of the
curve is driven by the same Brownian motion $Z$. This allows us to repeat the derivation used in the classical Heston model.

\subsubsection*{Replacing forward-variance exposure by a hedge option}
\label{sec:theory}
Starting from the target-price dynamics in~\eqref{eq:rough_price_dynamic}, we define
$$
\begin{aligned}
\Delta_t^C&=\partial_S \mathcal C(T_C-t,S_t,\xi_t)\\
A_t^C&=\partial_\xi \mathcal C(T_C-t,S_t,(\xi_t(u))_{u\geqslant t})
           \cdot((\kappa_{\alpha, \lambda}(u-t))_{u> t})
\end{aligned}
$$
Since the curve derivative is linear and every
forward variance is driven by the same $Z$,
$$
\partial_\xi \mathcal C(T_C-t,S_t,(\xi_t(u))_{u\geqslant t}) \cdot((d\xi_t(u))_{u > t})
 =\nu\sqrt{V_t}A_t^C\,\dd Z_t
$$
Thus the entire curve exposure reduces to one scalar exposure to the Brownian motion $Z$. Now let $H_t$ be the price of another traded option, with expiry
$T_H>T_C$, and define $\Delta_t^H$ and $A_t^H$ in the same way.
The forward-variance representation
\citep{ElEuchRosenbaumHedge} gives
$$
\begin{aligned}
\dd C_t&=\Delta_t^C\,\dd S_t
             +\nu\sqrt{V_t}A_t^C\,\dd Z_t,\\
\dd H_t&=\Delta_t^H\,\dd S_t
             +\nu\sqrt{V_t}A_t^H\,\dd Z_t.
\end{aligned}
$$
If $A_t^H\ne0$, the second equation gives
$$
\nu\sqrt{V_t}\,\dd Z_t
 =\frac{\dd H_t-\Delta_t^H\,\dd S_t}{A_t^H}.
$$
Substituting this into the target's dynamics gives
$$
\dd C_t=
 \left(\Delta_t^C-\frac{A_t^C}{A_t^H}\Delta_t^H\right)
 \dd S_t+\frac{A_t^C}{A_t^H}\,\dd H_t.
$$
We can therefore read off the replicating holdings directly:
$$
q_t^H=\frac{A_t^C}{A_t^H},\qquad
q_t^S=\Delta_t^C-q_t^H\Delta_t^H.
$$
A self-financing portfolio then satisfies
$$
\dd P_t=q_t^S\dd S_t+q_t^H\dd H_t=\dd C_t.
$$
With $P_0=C_0$, this gives the continuous-time replication identity
$\forall t \leq T_C \;\; P_{t}=C_{t}$.
\noindent
Appendix~\ref{appendix:prices-sensis} provides the semi-analytic Fourier formulas used to compute the various quantities above.

\section{Numerical experiments}
\label{sec:numerics}
We implement the self-financing rough Heston hedge on simulated rough Heston paths and
examine how discrete rebalancing affects its terminal hedging error. In the same five parameter configurations,
we compare this hedge with a classical Heston hedge recalibrated each trading day to the
option surface generated by the rough Heston market.

\subsection{Simulation and the forward-variance state}
\label{sec:simulation}
At each rebalancing date, pricing and hedging under the rough Heston model require the stock
price and the forward-variance curve. On a uniform time grid $t_n = n\Delta t$, we use
the hybrid quadratic-exponential (HQE) scheme to simulate
$$
\begin{aligned}
\dd \log S_t &= -\tfrac12 V_t\,\dd t
  +\sqrt{V_t}\bigl(\rho\,dZ_t+\sqrt{1-\rho^2}\,dW_t^\perp\bigr),\\
\dd\xi_t(u) &=
\nu\sqrt{V_t}\,
\kappa_{\alpha,\lambda}(u-t)\,\dd Z_t,
\qquad \kappa_{\alpha,\lambda}(r)
=
r^{\alpha-1}E_{\alpha,\alpha}(-\lambda r^\alpha),
\qquad r>0.
\end{aligned}
$$
We refer to \citet{Gatheral2022} for the full algorithm
and describe here how a step produces the state used for pricing
and hedging.

Suppose that we have simulated up to $t_{n-1}$ and have an
approximation $\widehat\xi_{t_{n-1}}(u)$ to the forward-variance
curve for $u\geq t_{n-1}$. At the next step, we need to sample
the stock and variance and update this curve. 
Over one simulation step, the log stock price therefore satisfies

$$
\begin{aligned}
\log S_{t_n}-\log S_{t_{n-1}}
&=-\tfrac12\underbrace{\int_{t_{n-1}}^{t_n}V_t\,dt}_{I_n}
  +\rho\underbrace{\int_{t_{n-1}}^{t_n}\sqrt{V_t}\,dZ_t}_{\chi_n}\\
&\quad+\sqrt{1-\rho^2}
  \int_{t_{n-1}}^{t_n}\sqrt{V_t}\,dW_t^\perp.
\end{aligned}
$$
Conditional on the variance path over the step, the integral
against $W^\perp$ is Gaussian with mean zero and variance $I_n$.
The variance at the end of the step satisfies
$$
\begin{aligned}
V_{t_n}=\xi_{t_n}(t_n)
 &=\xi_{t_{n-1}}(t_n)+U_n,\qquad
U_n&=\nu\int_{t_{n-1}}^{t_n}
       \kappa_{\alpha,\lambda}(t_n-s)\sqrt{V_s}\,\dd Z_s.
\end{aligned}
$$
The first term in $V_{t_n}$ is known at $t_{n-1}$ and is approximated by
$\widehat\xi_{t_{n-1}}(t_n)$. The new randomness is in $U_n$.
Recall that we also need to sample $\chi_n$ in order to update the stock.
We define the following deterministic coefficients
$$
\beta=\frac{\nu}{\Delta t}
          \int_0^{\Delta t}\kappa_{\alpha,\lambda}(r)\,\dd r \qquad
J=\nu^2\int_0^{\Delta t}\kappa_{\alpha,\lambda}(r)^2\,\dd r
$$
Decomposing the kernel into its average over the interval
and a residual, we obtain
$$
U_n=\beta\chi_n+\varepsilon_n,
$$
where
$$
\varepsilon_n=
\int_{t_{n-1}}^{t_n}
\left(\nu\kappa_{\alpha,\lambda}(t_n-s)-\beta\right)
\sqrt{V_s}\,dZ_s.
$$
It remains to jointly sample $\chi_n$ and $\varepsilon_n$.
Both random variables have zero mean conditional on $\mathcal F_{t_{n-1}}$.
Using the following approximation
$$\mathbb E[V_s\mid\mathcal F_{t_{n-1}}] \approx \overline{V}_n=\frac{m_n+(2\alpha-1)V_{t_{n-1}}}{2\alpha} \quad\text{  Where }\quad m_n=\max\{\widehat\xi_{t_{n-1}}(t_n),10^{-12}\}$$
It\^o's isometry yields
$$
\begin{aligned}
\mathbb E[\chi_n^2\mid\mathcal F_{t_{n-1}}]
&\approx\overline V_n\Delta t,\\
\mathbb E[\varepsilon_n^2\mid\mathcal F_{t_{n-1}}]
&\approx\overline V_n(J-\beta^2\Delta t),\\
\mathbb E[\chi_n\varepsilon_n\mid\mathcal F_{t_{n-1}}]
&\approx 0.
\end{aligned}
$$

A natural approach would therefore be to approximate
$\chi_n$ and $\varepsilon_n$ by two independent Gaussian
random variables matching these moments. However, such
a construction would allow the updated variance $V_{t_n}\approx m_n+\beta\chi_n+\varepsilon_n$
to take negative values.

To circumvent this difficulty, following
\citet{Gatheral2022}, we rewrite the variance update as
$$
V_{t_n}\approx
\underbrace{\left(\frac{m_n}{2}+\beta\chi_n\right)}
_{Y_n^\chi}
+
\underbrace{\left(\frac{m_n}{2}+\varepsilon_n\right)}
_{Y_n^\varepsilon}.
$$
It now suffices to approximate each of these two terms
by a nonnegative random variable with the appropriate
conditional mean and variance. To this end, we use the
quadratic-exponential (QE) scheme of \citet{Andersen2008}
and independently sample, conditionally on
$\mathcal F_{t_{n-1}}$,
$$
Y_n^\chi\sim\mathrm{QE}\left(
\frac{m_n}{2},\overline V_n\beta^2\Delta t
\right)\perp
Y_n^\varepsilon
\sim\mathrm{QE}\left(
\frac{m_n}{2},\overline V_n(J-\beta^2\Delta t)
\right)
$$

We finally recover the simulated quantities as
$$
\chi_n=\frac{Y_n^\chi-m_n/2}{\beta},
\qquad
\varepsilon_n=Y_n^\varepsilon-\frac{m_n}{2},
$$
so that
$$
V_{t_n}=Y_n^\chi+Y_n^\varepsilon\geq 0.
$$

We approximate the integrated variance over the step by the
trapezoidal rule and update the stock as
$$
\begin{aligned}
I_n&=\tfrac12(V_{t_{n-1}}+V_{t_n})\Delta t,\\
\log S_{t_n} &= \log S_{t_{n-1}} -\tfrac12 I_n+\rho\chi_n
   +\sqrt{(1-\rho^2)I_n}\,G_n,
\end{aligned}
$$
where $G_n$ is a fresh standard normal variable independent of
the two QE draws and of the simulated past. Finally, the shocks $\chi_1,\ldots,\chi_n$ generated so far
give the forward-variance approximation. For $u>t_n$, the exact
history representation and its numerical counterpart are
$$
\begin{aligned}
\xi_{t_n}(u)
 &=\xi_0(u)+\nu\int_0^{t_n}
             \kappa(u-s)\sqrt{V_s}\,\dd Z_s\\
\widehat\xi_{t_n}(u)
 &=\xi_0(u)+\nu\sum_{j=1}^n w_j(u)\chi_j, \qquad w_j(u) =\left(\frac{1}{\Delta t}
     \int_{t_{j-1}}^{t_j}\kappa(u-s)^2\,\dd s\right)^{1/2}\\
\xi_0(u)
 &=\theta + (V_0 - \theta)E_{\alpha, 1}(-\lambda u^\alpha).
\end{aligned}
$$

\subsection{The hedging experiment}
\label{sec:experiment}
\label{sec:accounting}
Let $0=t_0<t_1<\cdots<t_n=T_C$ be the rebalancing grid.
At each $t_k<T_C$, a hedging model determines the quantities
$q_k^S$ and $q_k^H$ of stock and hedge options to hold until
$t_{k+1}$, using the information available at $t_k$. The accounting
below applies to any such choice of positions. There are no transaction costs or position caps.

The portfolio starts with the target premium, so $P_0=C_0$.
After we establish the initial positions, the cash balance is
$$
B_0=C_0-q_0^SS_0-q_0^HH_0.
$$
At $t_k$, we hold $q_{k-1}^S$ units of the underlying and $q_{k-1}^H$ units of the hedge contract, and the current cash balance is $B_{k-1}$. The current portfolio value is therefore
$$P_{t_k} = q_{k-1}^S S_{t_k} + q_{k-1}^H H_{t_k} + B_{k-1}.$$
At $t_k$, the model prescribes new holdings $q_k^S$ and $q_k^H$.
For $j\in\{S,H\}$, let $\delta q_k^j=q_k^j-q_{k-1}^j$ denote the
number of units of asset $j$ bought at $t_k$. A negative value
denotes a sale. After rebalancing, wealth and cash satisfy
$$
\begin{aligned}
P_{t_k} &= q_{k}^S S_{t_k} + q_{k}^H H_{t_k} + B_{k}\\
B_k &= B_{k-1} - \delta q_k^S S_{t_k} - \delta q_k^H H_{t_k}.
\end{aligned}$$
No external cash is added or withdrawn. Borrowing is represented by a negative cash balance.
The terminal P\&L is
$$
\Pi=P_{T_C}-C_{T_C} =C_0-C_{T_C}
  +\sum_{k=1}^n q_{k-1}^S(S_{t_k}-S_{t_{k-1}})+\sum_{k=1}^n q_{k-1}^H(H_{t_k}-H_{t_{k-1}}).
$$

\subsubsection{Selection of market configurations}
We illustrate how the hedge performs with different degrees of roughness.
Changing $\alpha$ while holding the other parameters fixed would lead to different and
uncomparable market dynamics. We therefore look for ``similar'' configurations across the five
values $\alpha\in\{0.55,0.65,0.75,0.85,0.95\}$. We summarise the dynamics of each
market using two statistics computed from its daily log returns,
\[
  \text{annualised volatility} = \sqrt{252}\,s_r,
  \qquad
  \text{downside risk} = \frac{\bar r-q_{0.01}}{s_r},
\]
where $r$ is the sample of daily log returns for a given market, $\bar r$ and $s_r$ are
its mean and standard deviation, and $q_{0.01}=\operatorname{Quantile}_{0.01}(r)$.

Using a scrambled Sobol sequence, we draw $2{,}048$ parameter vectors
$(\lambda,\nu,\rho,V_0,\theta)$ within the bounds in Table~\ref{tab:sweep-bounds}. We evaluate each
vector at all five values of $\alpha$, giving $10{,}240$ configurations. For each
configuration, we simulate $10{,}000$ paths over six months (126 trading days) and compute both
statistics from the close-to-close daily log returns pooled across paths and dates.

\begin{table}[H]
  \centering
  \caption{Parameter bounds used in the Sobol search at each fixed value of $\alpha$.}
  \label{tab:sweep-bounds}
  \begin{tabular}{lrrrrr}
    \toprule
    Bound & $\lambda$ & $\nu$ & $\rho$ & $V_0$ & $\theta$ \\
    \midrule
    Lower & 0.5 & 0.08 & $-0.95$ & 0.0225 & 0.0225 \\
    Upper & 5.0 & 0.80 & $-0.05$ & 0.0900 & 0.0900 \\
    \bottomrule
  \end{tabular}
\end{table}

We compute the median of each statistic across all $10{,}240$ configurations and select
one parameter vector per $\alpha$ with both statistics close to their respective medians.
In the five selected configurations (Table~\ref{tab:selected-markets}), annualised volatility ranges from $24.11\%$
to $24.31\%$, and the downside risk lies between $2.95$ and $2.99$
daily standard deviations below the mean.

\begin{table}[H]
  \centering
  \caption{Rough Heston parameters for the five selected configurations.}
  \label{tab:selected-markets}
  \begin{tabular}{rrrrrr}
    \toprule
    $\alpha$ & $\lambda$ & $\nu$ & $\rho$ & $V_0$ & $\theta$ \\
    \midrule
    0.55 & 2.171590 & 0.263436 & $-0.200487$ & 0.043745 & 0.070383 \\
    0.65 & 1.970563 & 0.305908 & $-0.409646$ & 0.039341 & 0.080627 \\
    0.75 & 2.538557 & 0.383022 & $-0.693554$ & 0.033892 & 0.080454 \\
    0.85 & 2.021868 & 0.471464 & $-0.817782$ & 0.060800 & 0.055079 \\
    0.95 & 2.015617 & 0.635217 & $-0.724075$ & 0.076335 & 0.029457 \\
    \bottomrule
  \end{tabular}
\end{table}

\subsection{Discretisation error}
\label{sec:discretisation}

The self-financing portfolio derived above replicates the target contract in continuous time.
In practice, the positions are held fixed between rebalancing dates while the stock price and
forward-variance curve continue to evolve. As a check on the numerical implementation, we
examine how the terminal hedging error changes with rebalancing frequency.

\begin{figure}[!htb]
  \centering
  \includegraphics[width=\linewidth]{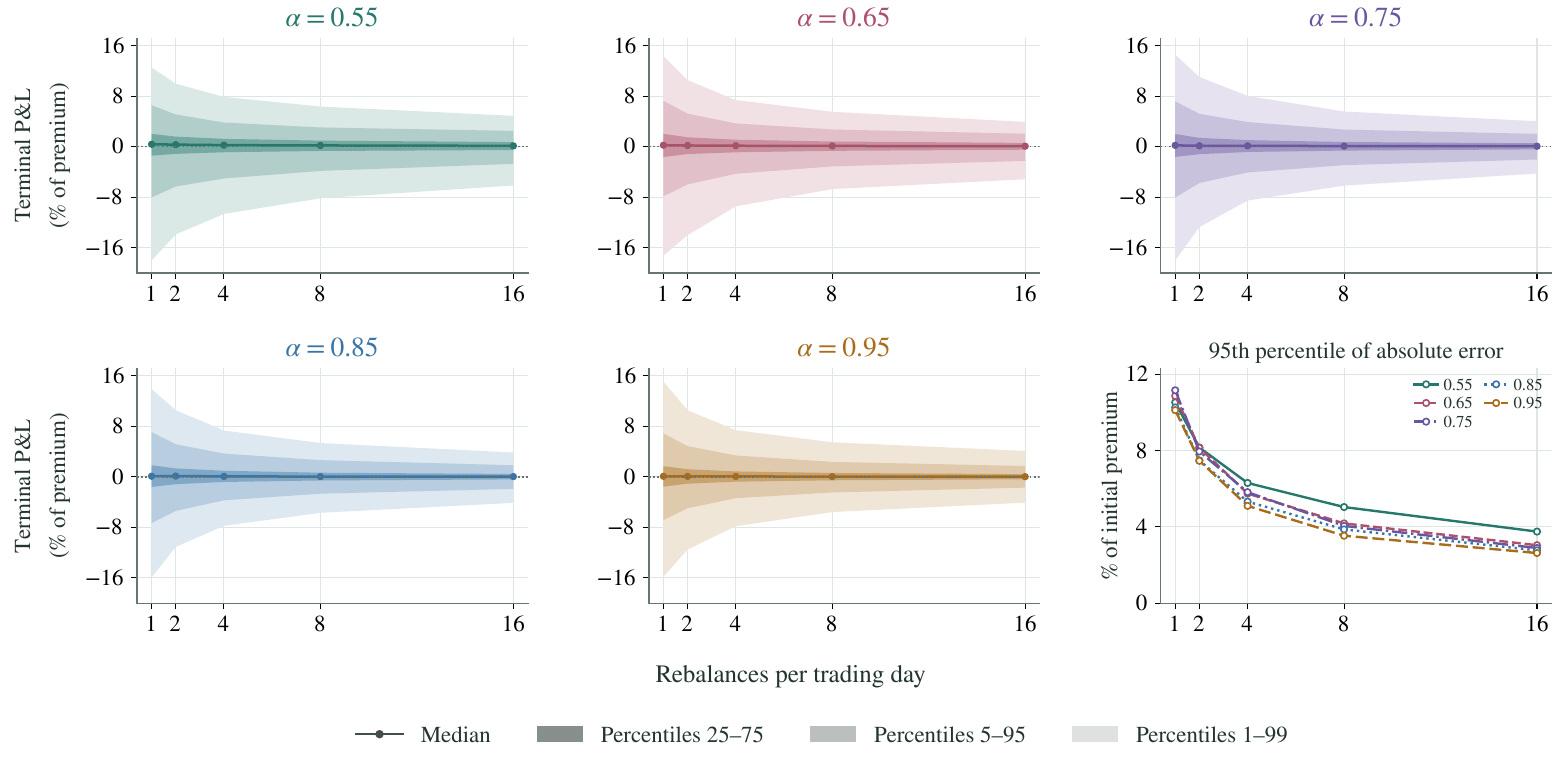}
  \caption{Discrete rebalancing in the five selected rough Heston configurations. Each of the first
five panels shows how the distribution of signed terminal P\&L varies with the
number of rebalances per trading day. The line marks the median. From darkest
to lightest, the shaded bands span the 25th to 75th, 5th to 95th, and 1st to
99th percentiles. The lower-right panel compares the 95th percentile of
absolute terminal hedging error across selected configurations. All P\&L values are expressed
as percentages of the initial target premium.}
  \label{fig:discretisation}
\end{figure}

The target is a six-month call (126 trading days) and the hedge option is a one-year call,
both at the money at inception. For each of the five selected parameter configurations in Table~\ref{tab:selected-markets},
we simulate $N=10{,}000$ independent paths with $16$ simulation steps per trading day.
On each path, we run the rough Heston hedge at $m\in\{1,2,4,8,16\}$ rebalances per day,
using nested subsets of the same simulation grid. A hedging procedure trading once a day holds its
positions for 16 simulation steps, whereas a hedging procedure trading 16 times a day updates them at
every step. Results are given in Figure~\ref{fig:discretisation}.

\begin{samepage}
Let $\Pi_i^{(m)}$ denote the terminal hedging P\&L on path $i$ at frequency $m$, and let $C_0$
be the initial target premium. For each market, we also report the empirical 95th percentile of
the absolute terminal hedging error as a percentage of that premium,
\[
\widehat q_{0.95}(m)
=\operatorname{Quantile}_{0.95}\!\left(
  \left\{100\,\frac{|\Pi_i^{(m)}|}{C_0}\right\}_{i=1}^{N}
\right).
\]
\end{samepage}

In all five parameter configurations, the distribution of terminal P\&L concentrates around zero as rebalancing becomes more frequent (Figure~\ref{fig:discretisation}). The 95th percentile of
absolute error falls at each doubling of the rebalancing frequency. For $\alpha=0.95$, it falls
from $10.13\%$ of the initial target premium at one rebalance per day to $2.63\%$ at sixteen.

\subsection{Model error}
\label{sec:heston-comparison}

Studies such as that of \citet{GatheralJaissonRosenbaum2014} provide empirical evidence for the roughness of volatility.
Following these observations, it is legitimate to wonder what error a practitioner would incur by using a popular model if the true market dynamics followed the rough Heston model. We consider one standard
choice, classical Heston \citep{Heston1993}, and compare its
hedging performance with that of the rough Heston hedge, which uses the true model
parameters and the HQE scheme's forward-variance curve.

Throughout this experiment, we use $10{,}000$ simulated paths
per configuration and rebalance four times per trading day.
The six-month simulation horizon contains $504$ HQE steps,
with rebalancing at each step. We hedge six-month calls at three target strikes.
With $S_0=100$, the calls with strikes $90$, $100$ and $110$ are initially
in the money, at the money and out of the money, respectively. In each case,
the hedge option is the same one-year call, with strike $100$. Thus,
\[
T_C=\frac12,
\qquad
T_H=1,
\qquad
K_C\in\{90,100,110\},\qquad K_H=S_0=100.
\]
For each target, both portfolios start with $P_0=C_0$, where $C_0$ is the true
price of the target option in the simulated rough Heston market. On each path, both
strategies trade the same stock and hedge option at the same prices and rebalancing
times. With initial capital and trading conditions held fixed, differences in
terminal P\&L reflect the positions each strategy takes. Terminal P\&Ls are
computed using the self-financing accounting in Section~\ref{sec:accounting}.
We use the five selected configurations from Table~\ref{tab:selected-markets}.

\paragraph{Classical Heston.}

We recall from \eqref{eq:classic-heston-dynamics} that the classical
Heston dynamics are
\[
\begin{aligned}
dS_t &= S_t\sqrt{V_t}
  \bigl(\rho\,dZ_t+\sqrt{1-\rho^2}\,dW_t^\perp\bigr),\\
dV_t &= \lambda(\theta-V_t)\,dt
       +\nu\sqrt{V_t}\,dZ_t.
\end{aligned}
\]
The model has five parameters, $\vartheta=(\lambda,\theta,\nu,\rho,v)$. At each rebalancing date, we compute the stock and variance
sensitivities of the target and hedge options under the fitted
model. If we write their Heston prices as $C_t^{\mathrm{Hes}}$
and $H_t^{\mathrm{Hes}}$, the hedge derived in
\eqref{eq:classic-heston-hedge} takes the form
\[
q_t^{H,\mathrm{Hes}}
=
\frac{\partial_V C_t^{\mathrm{Hes}}}
     {\partial_V H_t^{\mathrm{Hes}}},
\qquad
q_t^{S,\mathrm{Hes}}
=
\partial_S C_t^{\mathrm{Hes}}
-
q_t^{H,\mathrm{Hes}}\partial_S H_t^{\mathrm{Hes}}.
\]
\noindent
In practice, as market prices change, participants recalibrate their models to observed volatility surfaces. To reflect this market practice, we
refit all five parameters at the beginning of each trading
day. At a calibration date $t_d$, we generate an option
surface from the true rough Heston dynamics using the
current spot $S_{t_d}$ and reconstructed forward-variance
curve $\widehat\xi_{t_d}$. We then choose the Heston inputs
$\widehat\vartheta_d$ to fit these market prices. The five fitted values are held fixed until the next daily
calibration. At each intraday rebalance, we update the spot
and remaining contract maturities, recompute the four
sensitivities above and adjust the portfolio holdings. The appendix describes the practical details of the calibration.

\paragraph{Results.}

\begin{figure}[!htb]
 \centering
 \includegraphics[width=.90\linewidth]{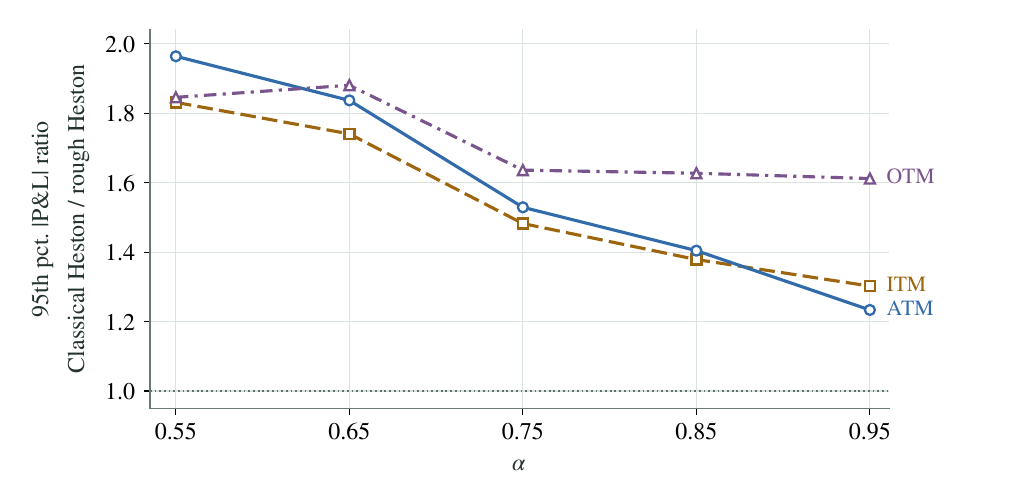}
 \caption{Ratio of the 95th percentiles of absolute terminal P\&L (classical Heston
 divided by rough Heston), by initial target moneyness.
 A ratio above one indicates a larger error at this percentile for classical Heston.}
 \label{fig:heston-comparison}
\end{figure}

Figure~\ref{fig:heston-comparison} compares the 95th percentiles of absolute
terminal P\&L. Unsurprisingly, the classical Heston percentile exceeds the rough Heston percentile
at every strike in every market. For the at-the-money target, their ratio
decreases from $1.96$ at $\alpha=0.55$ to $1.23$ at $\alpha=0.95$. At
$\alpha=0.95$, the ratio is $1.30$ for the in-the-money target and $1.61$
for the out-of-the-money target.

\begin{figure}[!htbp]
 \centering
 \includegraphics[width=.49\linewidth]{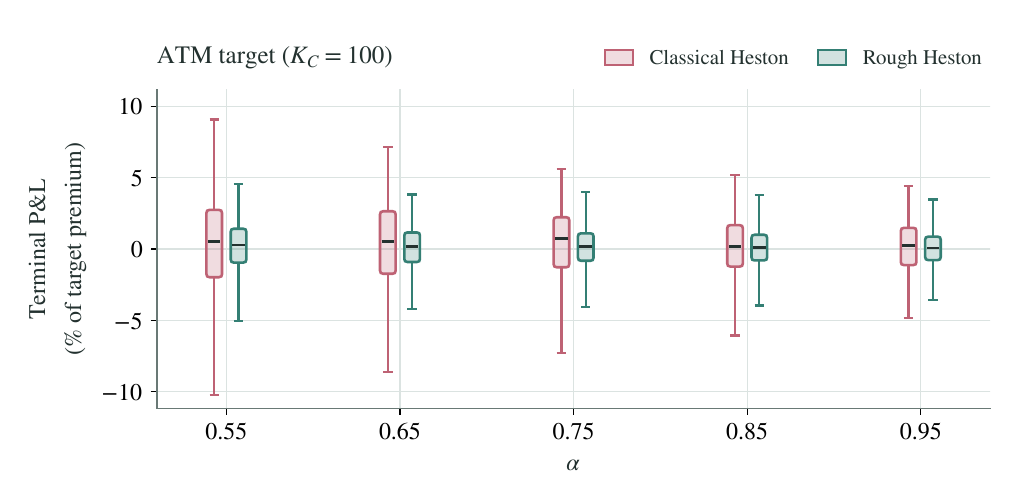}\par\smallskip
 \includegraphics[width=.49\linewidth]{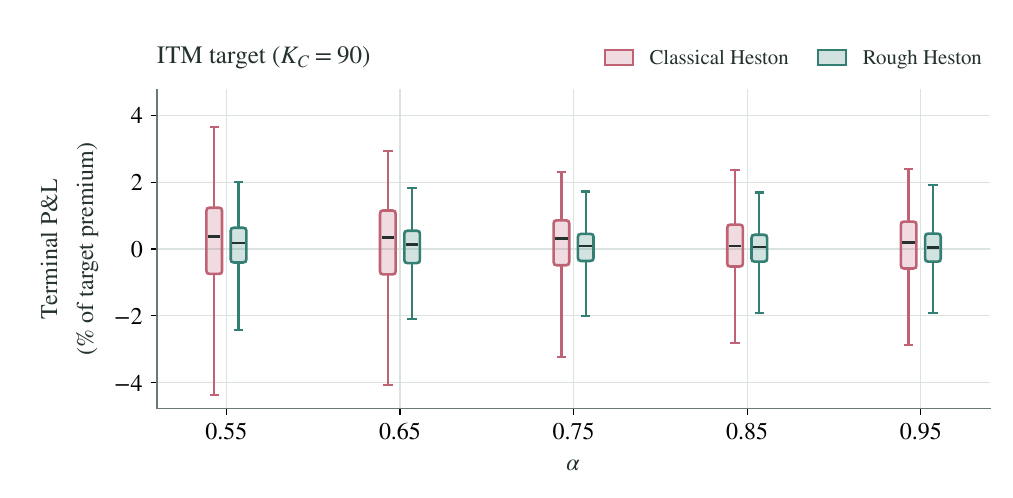}\hfill
 \includegraphics[width=.49\linewidth]{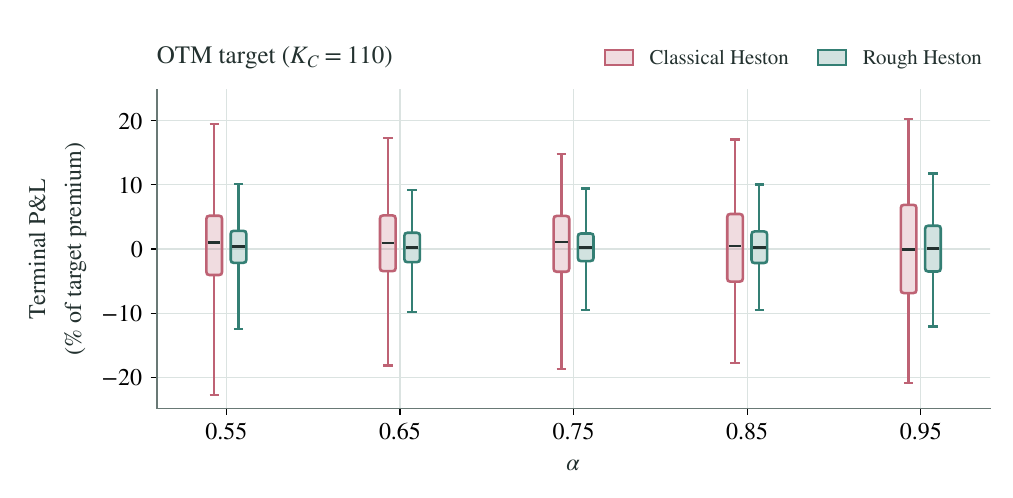}
 \caption{Terminal hedging P\&L for the at-the-money (top centre), in-the-money (lower left)
 and out-of-the-money (lower right) targets. Each panel shows signed P\&L as a percentage of the initial target premium.
 Boxes span the interquartile range, centre lines mark medians and whiskers mark the
 5th and 95th percentiles. The vertical scales differ across panels.}
 \label{fig:target-distributions}
\end{figure}

Figure~\ref{fig:target-distributions} shows the terminal P\&L distributions as
percentages of each target's initial premium. For both strategies, the
95th percentile of absolute terminal P\&L is largest for the out-of-the-money
target in each of the five configurations. At $\alpha=0.55$, for example, the rough Heston
and classical Heston percentiles are $6.79\%$ and $13.33\%$ for the at-the-money
target and $16.56\%$ and $30.57\%$ for the out-of-the-money target.

\FloatBarrier
\section{Conclusion}
\label{sec:conclusion}

Hedging a European option in rough Heston is a simple task. The stock and one other option
suffice, provided the second option is sensitive to changes in variance. One needs only compute hedge quantities properly, and to depart from the traditional hedge insensitivity viewpoint. Our numerical
examples illustrate the cost of getting the volatility dynamics wrong. Even with daily
recalibration, the classical Heston hedge produced significantly larger errors in the tails, inviting practitioners to revisit some standard practices.

\newpage
\appendix
\section{Numerical evaluation of prices and hedge sensitivities}
\label{app:numerical-evaluation}
\subsection{Derivation of the forward-variance representation}
\label{app:forward-variance-representation}

Following \citet[proof of Proposition~3.1]{ElEuchRosenbaumHedge}, we first
rewrite the variance equation. Set
$dY_s=\lambda(\theta-V_s)\,ds+\nu\sqrt{V_s}\,dZ_s$, so that
\eqref{eq:RoughHeston} reads $V_u-V_0=\int_0^u K_\alpha(u-s)\,dY_s$.
Let $\kappa=\kappa_{\alpha,\lambda}$ solve
$K_\alpha=\kappa+\lambda\,\kappa*K_\alpha$, where $*$ denotes convolution.
Since the Laplace transform of $K_\alpha$ is $p^{-\alpha}$, we obtain
\[
\widehat\kappa(p)=\frac{p^{-\alpha}}{1+\lambda p^{-\alpha}}
                 =\frac{1}{p^\alpha+\lambda},
\qquad
\kappa(r)=r^{\alpha-1}E_{\alpha,\alpha}(-\lambda r^\alpha).
\]
Substituting the kernel identity into the variance equation and applying
stochastic Fubini gives
\[
\begin{aligned}
V_u-V_0
 &=\int_0^u\kappa(u-s)\,dY_s
   +\lambda\int_0^u\kappa(u-s)(V_s-V_0)\,ds\\
 &=\lambda(\theta-V_0)\int_0^u\kappa(r)\,dr
   +\nu\int_0^u\kappa(u-s)\sqrt{V_s}\,dZ_s.
\end{aligned}
\]
The stochastic integral has mean zero, so the initial forward variance is
\[
\xi_0(u)=V_0+\lambda(\theta-V_0)\int_0^u\kappa(r)\,dr
        =\theta+(V_0-\theta)E_{\alpha,1}(-\lambda u^\alpha).
\]
For fixed $u$ and $t<u$, the integral from $t$ to $u$ has zero conditional
mean given $\mathcal F_t$. Hence
\[
\xi_t(u)=\mathbb E^{\mathbb Q}[V_u\mid\mathcal F_t]
        =\xi_0(u)+\nu\int_0^t\kappa(u-s)\sqrt{V_s}\,dZ_s,
\qquad
d\xi_t(u)=\nu\,\kappa(u-t)\sqrt{V_t}\,dZ_t.
\]

\subsection{Fourier inversion}
In what follows, $z$ denotes a complex argument. Our numerical implementation relies on Fourier-based semi-closed-form pricing formulas \citep{Lewis2001}. The central object in these methods is the transform of the log return, defined by
\begin{equation}
\label{eq:conditional-transform}
\Phi_t(z,\tau)
=
\mathbb E\left[
\exp\left(z\log\frac{S_{t+\tau}}{S_t}\right)
\middle|\mathcal F_t
\right],
\qquad \tau=T-t.
\end{equation}
Consider a European call with strike $K$ and expiry $T$.
Set
\begin{equation}
\label{eq:fourier-integrand}
z_v=\frac12+\mathrm{i}v,
\qquad
\Psi_t(v;K,T)
=
e^{\mathrm{i}v\log(S_t/K)}\Phi_t(z_v,T-t).
\end{equation}
At zero interest and dividend rates, its price is
\begin{equation}
\label{eq:fourier-price}
C_t(K,T)
=
S_t-\frac{\sqrt{S_tK}}{\pi}
\int_0^\infty
\frac{\operatorname{Re}\Psi_t(v;K,T)}
     {v^2+1/4}\,dv.
\end{equation}
All subsequent sensitivities are derived from this expression. In this section, we detail how we compute these quantities and the practical choices we made, starting with the characteristic function.

\subsection{The characteristic function}
\label{sec:characteristic-function}
\subsubsection{Heston model}

Under the classical Heston model, the characteristic function of the log return has the exponential-affine form \citep{Heston1993}
\begin{equation}
\label{eq:heston-transform}
\Phi_t(z,\tau)
=
\exp\!\left(a(z,\tau)+B(z,\tau)V_t\right),
\qquad \tau=T-t.
\end{equation}
For a given $z$, write
$$
b=\lambda-\rho\nu z,
\qquad
d=\sqrt{b^2-\nu^2z(z-1)},
\qquad
g=\frac{b-d}{b+d},
$$
where the square root is chosen to have a nonnegative real part.
The coefficients are
\begin{equation}
\label{eq:heston-transform-coefficients}
\begin{aligned}
a(z,\tau)
&=
\frac{\lambda\theta}{\nu^2}
\left[
(b-d)\tau
-2\log\!\left(\frac{1-ge^{-d\tau}}{1-g}\right)
\right],\\
B(z,\tau)
&=
\frac{b-d}{\nu^2}
\frac{1-e^{-d\tau}}{1-ge^{-d\tau}}.
\end{aligned}
\end{equation}
Differentiating with
respect to variance gives
$$
\partial_V\Phi_t(z,\tau)=B(z,\tau)\Phi_t(z,\tau).
$$
This derivative is used to compute hedge coefficients under the Heston model.

\subsubsection{Rough Heston model}
In the rough Heston case, the characteristic function depends on the forward-variance curve. We first
introduce $h$, the solution of the following Riccati equation in integral form.
\begin{equation}
\label{eq:rough-heston-riccati}
\begin{aligned}
h(z,r)
&=
\int_0^r K_\alpha(r-s)F(z,h(z,s))\,ds,\;\;h(z,0) = 0\\
F(z,y)
&=
\tfrac12 z(z-1)+(\rho\nu z-\lambda)y
+\tfrac12\nu^2y^2.
\end{aligned}
\end{equation}
Let us also define $G$ as follows:
\begin{equation}
\label{eq:rough-heston-transform-kernel}
G(z,r)=F(z,h(z,r))+\lambda h(z,r).
\end{equation}
Following \citet{ElEuchRosenbaumCF,ElEuchRosenbaumHedge}, we write
\begin{equation}
\label{eq:rough-heston-transform}
\Phi_t(z,\tau)
=
\exp\!\left(
\int_0^\tau G(z,\tau-r)\,\xi_t(t+r)\,dr
\right).
\end{equation}
For each Fourier argument $z$, we compute $h(z,\cdot)$ from
\[
h(z,s)
=
\frac{1}{\Gamma(\alpha)}
\int_0^s (s-u)^{\alpha-1}F(z,h(z,u))\,du,
\qquad h(z,0)=0.
\]
We use implicit piecewise-linear product integration \citep[Appendix~D.2]{HagerKreher2026} on a
deterministic grid $0=s_0<\cdots<s_N$.

\paragraph{Piecewise-linear approximation.}\[
h_j\approx h(z,s_j),
\qquad
F_j=F(z,h_j),
\qquad
\Delta_j=s_{j+1}-s_j.
\]
On an interval $[s_j,s_{j+1}]$, we approximate the nonlinear
term by
\[
F(z,h(z,u))
\approx
\frac{s_{j+1}-u}{\Delta_j}F_j
+
\frac{u-s_j}{\Delta_j}F_{j+1}.
\]
At step $i$, integration over all intervals preceding $s_i$
therefore gives
\[
h_i
=
\sum_{j=0}^{i-1}
\left(
L_{ij}F_j+R_{ij}F_{j+1}
\right),
\]
where
\[
\begin{aligned}
L_{ij}
&=
\frac{1}{\Gamma(\alpha)}
\int_{s_j}^{s_{j+1}}
(s_i-u)^{\alpha-1}
\frac{s_{j+1}-u}{\Delta_j}\,du,\\
R_{ij}
&=
\frac{1}{\Gamma(\alpha)}
\int_{s_j}^{s_{j+1}}
(s_i-u)^{\alpha-1}
\frac{u-s_j}{\Delta_j}\,du.
\end{aligned}
\]

\paragraph{Evaluation of the weights.}
Write
\[
d_{ij}=s_i-s_j,
\qquad
e_{ij}=s_i-s_{j+1},
\]
and define
\[
I_{ij}^{(0)}
=
\frac{d_{ij}^{\alpha}-e_{ij}^{\alpha}}{\alpha},
\qquad
I_{ij}^{(1)}
=
\frac{d_{ij}^{\alpha+1}-e_{ij}^{\alpha+1}}{\alpha+1}.
\]
Changing variables to $x=s_i-u$ yields
\[
L_{ij}
=
\frac{I_{ij}^{(1)}-e_{ij}I_{ij}^{(0)}}
     {\Delta_j\Gamma(\alpha)},
\qquad
R_{ij}
=
\frac{d_{ij}I_{ij}^{(0)}-I_{ij}^{(1)}}
     {\Delta_j\Gamma(\alpha)}.
\]
Combining the contributions from adjacent intervals gives
\[
h_i=\sum_{j=0}^{i}w_{ij}F_j,
\]
with
\[
w_{i0}=L_{i0},
\qquad
w_{ij}=R_{i,j-1}+L_{ij}\quad(1\leq j<i),
\qquad
w_{ii}=R_{i,i-1}.
\]
In particular, the diagonal weight is
\[
w_{ii}
=
\frac{(s_i-s_{i-1})^\alpha}{\Gamma(\alpha+2)}.
\]
For the first update,
\[
w_{10}
=
\frac{\alpha s_1^\alpha}{\Gamma(\alpha+2)},
\qquad
w_{11}
=
\frac{s_1^\alpha}{\Gamma(\alpha+2)}.
\]
The initial nonlinear value is
$F_0=F(z,0)=z(z-1)/2$.

For intervals satisfying $x=\Delta_j/d_{ij}<10^{-3}$,
the implementation evaluates the weights using a series to
avoid cancellation in the differences of powers.
Define
\[
b_0=1,
\qquad
b_n=b_{n-1}\frac{n-\alpha}{n}x,
\qquad n=1,\ldots,6.
\]
The expressions used are
\[
L_{ij}
\approx
\frac{\Delta_jd_{ij}^{\alpha-1}}{\Gamma(\alpha)}
\sum_{n=0}^{6}\frac{b_n}{(n+1)(n+2)},
\qquad
R_{ij}
\approx
\frac{\Delta_jd_{ij}^{\alpha-1}}{\Gamma(\alpha)}
\sum_{n=0}^{6}\frac{b_n}{n+2}.
\]

\paragraph{Implicit update and root selection.}
Starting from $h_0=0$, we advance sequentially.
At step $i$, all values $F_0,\ldots,F_{i-1}$ are available,
so we first compute
\[
R_i=\sum_{j=0}^{i-1}w_{ij}F_j.
\]
The remaining equation is
\[
h_i=R_i+w_{ii}F(z,h_i).
\]
Substituting
\[
F(z,h)
=
\frac12z(z-1)
+(\rho\nu z-\lambda)h
+\frac12\nu^2h^2
\]
gives
\[
a_i h_i^2+b_i h_i+c_i=0,
\]
where
\[
a_i=\frac{\nu^2}{2}w_{ii},
\qquad
b_i=(\rho\nu z-\lambda)w_{ii}-1,
\qquad
c_i=R_i+\frac12z(z-1)w_{ii}.
\]
We evaluate the smaller-magnitude root using a stable
quadratic formula.

Computing the history contribution requires $O(i)$ operations
at step $i$, giving an overall cost of $O(N^2)$ per Fourier
argument. For fixed model parameters and numerical grids, the
Riccati tables are computed once and reused across simulated paths.

Once $h(z,s_i)$ is available, we also tabulate
\[
G(z,s_i)
=
F(z,h(z,s_i))+\lambda h(z,s_i).
\]
Both tables are deterministic for fixed model parameters and
numerical grids, and are reused across simulated paths.
At a rebalancing date $t$, write $\tau=T-t$ for the time to maturity and use the quadrature grid
\[
0=r_0<\cdots<r_m=\tau.
\]
\noindent
We approximate the integral in the exponent of
\eqref{eq:rough-heston-transform} using the composite
trapezoidal rule. If we write
\[
f_j(z)
=
\widehat G(z,\tau-r_j)\,
\widehat\xi_t(t+r_j),
\]
the contribution of the interval $[r_j,r_{j+1}]$ is
\[
\int_{r_j}^{r_{j+1}}
G(z,\tau-r)\,\widehat\xi_t(t+r)\,dr
\approx
\frac{r_{j+1}-r_j}{2}
\bigl(f_j(z)+f_{j+1}(z)\bigr).
\]
Thus, we interpolate the product appearing in the integrand
linearly between consecutive quadrature nodes. Collecting
the contributions at each node gives the weights
\[
w_0=\frac{r_1-r_0}{2},
\qquad
w_j=\frac{r_{j+1}-r_{j-1}}{2},
\quad 1\leq j\leq m-1,
\qquad
w_m=\frac{r_m-r_{m-1}}{2}.
\]

\noindent
To evaluate $G$ at the required arguments, let $G_i(z)$
denote its precomputed value at the Riccati time node $s_i$.
For $q=\tau-r_j\in[s_i,s_{i+1}]$, we use
\[
\theta=\frac{q-s_i}{s_{i+1}-s_i},
\qquad
\widehat G(z,q)
=
(1-\theta)G_i(z)+\theta G_{i+1}(z).
\]
At a table node, this interpolation returns the stored value.
The resulting approximation is
\begin{equation}
\label{eq:rough-heston-discrete-transform}
\widehat\Phi(z,\tau)
=
\exp\!\left(
\sum_{j=0}^{m} w_j\,
\widehat G(z,\tau-r_j)\,
\widehat\xi_t(t+r_j)
\right).
\end{equation}

\noindent
For each Fourier node $z$ and maturity $\tau$, the coefficients
\[
K_j(z,\tau)=w_j\,\widehat G(z,\tau-r_j)
\]
can be precomputed. Evaluating the exponent then amounts to
a weighted sum of the reconstructed forward-variance values,
requiring $O(m)$ operations per Fourier node.
The same Riccati table supplies $h(z,\tau)$ for the variance
sensitivity, using linear interpolation when $\tau$ lies
between two table nodes.

\subsection{Prices and sensitivities}
\label{appendix:prices-sensis}
\paragraph{Numerical Fourier inversion.}
Once $\Phi_t$ has been evaluated, we compute call prices
from \eqref{eq:fourier-price}. We truncate the Fourier integral
at a finite cutoff $U$ and apply $N_v$-point Gauss--Legendre
quadrature on $[0,U]$.

\noindent
Let $x_f$ and $q_f$, for $f=1,\ldots,N_v$, be the
Gauss--Legendre nodes and weights on $[-1,1]$.
The corresponding nodes and weights on $[0,U]$ are
\[
v_f=\frac{U}{2}(1+x_f),
\qquad
\omega_f=\frac{U}{2}q_f.
\]
These are the Fourier nodes used to construct the Riccati
tables, with complex arguments $z_f=\frac12+\mathrm{i}v_f$.
At each node, we form
\[
\widehat\Psi_t(v_f;K,T)
=
\exp\!\left(\mathrm{i}v_f\log(S_t/K)\right)
\widehat\Phi(z_f,\tau),
\qquad \tau=T-t.
\]
The exponential factor introduces the dependence on
spot and strike.

\noindent
Absorbing the denominator of the Fourier integrand into
the quadrature weights, we define
\[
W_f=\frac{\omega_f}{v_f^2+1/4}.
\]
The numerical call price is then
\begin{equation}
\label{eq:fourier-price-discrete}
\widehat C_t(K,T)
=
S_t-\frac{\sqrt{S_tK}}{\pi}
\sum_{f=1}^{N_v}
W_f\,
\operatorname{Re}\!\left[
\exp\!\left(\mathrm{i}v_f\log(S_t/K)\right)
\widehat\Phi(z_f,\tau)
\right].
\end{equation}
The nodes $v_f$ and weights $W_f$ depend only on the
chosen Fourier grid and are precomputed.

\noindent
For a fixed path, rebalancing date and maturity, the
transform values $\widehat\Phi(z_f,\tau)$ are shared by
all strikes. Each additional strike requires evaluating
the phase factors and accumulating the weighted sum,
at a cost of $O(N_v)$ operations.
For each node, write
\[
z_f=\frac12+\mathrm{i}v_f,
\qquad
\widehat\Psi_f
=
\exp\!\left(\mathrm{i}v_f\log(S_t/K)\right)
\widehat\Phi(z_f,\tau),
\qquad
H_f=\widehat h(z_f,\tau),
\]
where $\tau=T-t>0$. The value $H_f$ is obtained from
the precomputed Riccati table, using linear interpolation
when $\tau$ lies between two time nodes.

\noindent
Applying the Fourier quadrature gives
\begin{align}
\widehat\Delta_t^C
&=
1-\frac{\sqrt{K/S_t}}{\pi}
\sum_{f=1}^{N_v}
W_f\,\operatorname{Re}\!\left[z_f\widehat\Psi_f\right],
\label{eq:fourier-delta-discrete}
\\
\widehat A_t^C
&=
-\frac{\sqrt{S_tK}}{\pi}
\sum_{f=1}^{N_v}
W_f\,\operatorname{Re}\!\left[H_f\widehat\Psi_f\right].
\label{eq:fourier-variance-exposure-discrete}
\end{align}
To reuse the intermediate quantities from the price
calculation, define
\[
P_f=W_f\operatorname{Re}\widehat\Psi_f,
\qquad
Q_f=W_f\operatorname{Im}\widehat\Psi_f.
\]
The contributions to the three sums are then
\[
P_f,
\qquad
\frac12 P_f-v_fQ_f,
\qquad
\operatorname{Re}(H_f)P_f-\operatorname{Im}(H_f)Q_f,
\]
for the price, stock sensitivity and forward-variance
exposure, respectively.

\noindent
Once the transform values are available, all three
quantities are accumulated in a single pass through
the Fourier nodes, requiring $O(N_v)$ operations per strike.

\paragraph{Variance sensitivity in classical Heston.}
In the classical Heston model \eqref{eq:classic-heston-dynamics}, differentiating with respect to the current variance,
while holding spot and the other model parameters fixed,
gives
\[
\partial_V\Phi_t(z,\tau)
=
B(z,\tau)\Phi_t(z,\tau).
\]
Since
\[
\Psi_t(v;K,T)
=
e^{\mathrm{i}v\log(S_t/K)}\Phi_t(z_v,\tau),
\qquad z_v=\frac12+\mathrm{i}v,
\]
differentiating the Fourier pricing formula yields
\begin{equation}
\label{eq:heston-variance-sensitivity}
\partial_V C_t(K,T)
=
-\frac{\sqrt{S_tK}}{\pi}
\int_0^\infty
\frac{
\operatorname{Re}\!\left[
B(z_v,\tau)\Psi_t(v;K,T)
\right]
}{
v^2+1/4
}\,dv.
\end{equation}

\noindent
Using the same Fourier nodes and weights as for the price,
we approximate this sensitivity by
\[
\partial_V C_t(K,T)
\approx
-\frac{\sqrt{S_tK}}{\pi}
\sum_{f=1}^{N_v}
W_f\,
\operatorname{Re}\!\left[
B(z_f,\tau)\Psi_t(v_f;K,T)
\right].
\]
Thus, the Heston price, stock sensitivity and variance
sensitivity use the respective Fourier multipliers
$1$, $z_f$ and $B(z_f,\tau)$.
For the calibrated Heston hedge, the variance derivative
is evaluated at the fitted variance, with the other
fitted parameters held fixed.

\subsection{Time grids and numerical parameters}
\label{app:numerical-grids}

The numerical evaluation involves a time grid for the
Riccati equation, a time grid for integrating the
forward-variance curve, and a frequency grid for Fourier
inversion. Their resolutions are chosen according to the
time to maturity of the option.

\paragraph{Construction of the time grids.}
For a horizon $L>0$, let $p$ denote a nominal number of
uniform intervals per year and let $e$ denote the number
of additional nodes near the origin. Define
\[
n(L,p)=\max\!\left(1,\left\lfloor Lp+\frac12\right\rfloor\right).
\]
We construct the grid
\begin{equation}
\label{eq:endpoint-refined-grid}
\mathcal E(L;p,e)
=
\left\{
\frac{kL}{n(L,p)}
\,\middle|\,
k=0,\ldots,n(L,p)
\right\}
\cup
\left\{
L\,10^{-10(1-k/e)}
\,\middle|\,
k=0,\ldots,e-1
\right\},
\end{equation}
then sort its elements and remove duplicates.

\noindent
The uniform component controls resolution over the full
interval. The geometric component provides additional
resolution near zero, where the fractional Riccati
solution has its strongest initial variation.
In particular, the smallest added time is $10^{-10}L$.

\noindent
The Riccati grid is
\[
\{s_0,\ldots,s_N\}
=
\mathcal E(L;p_h,e_h).
\]
For an option with time to maturity $\tau\leq L$, the
forward-curve integration grid is the sorted union
\begin{equation}
\label{eq:forward-curve-integration-grid}
\begin{aligned}
\mathcal R_\tau
={}&
\mathcal E(\tau;p_\xi,e_\xi)
\\
&\cup
\{s_i \mid 0\leq s_i\leq\tau\}
\\
&\cup
\{\tau-s_i \mid 0\leq s_i\leq\tau\}.
\end{aligned}
\end{equation}
The reflected nodes ensure that the integration grid
contains the points at which
$r\mapsto\widehat G(z,\tau-r)$ changes its linear
interpolation segment.

\paragraph{Maturity-dependent resolutions.}
In the main experiment, one simulation and rebalancing
interval is
\[
\delta=\frac{1}{1008}\ \text{year},
\]
corresponding to four intervals per trading day.
Table~\ref{tab:numerical-grids} gives the numerical
settings used in our implementation.

\begin{table}[htbp]
\centering
\small
\begin{tabular}{lrrrr}
\hline
Use or time to maturity
& $U$ & $N_v$ & $(p_h,e_h)$ & $(p_\xi,e_\xi)$ \\
\hline
Rolling market surface
& 800 & 512 & $(256,64)$ & $(512,64)$ \\
Fixed option, $\tau>32\delta$
& 3200 & 1024 & $(256,128)$ & $(512,128)$ \\
$8\delta<\tau\leq32\delta$
& 6400 & 1600 & $(4032,128)$ & $(4032,128)$ \\
$2\delta<\tau\leq8\delta$
& 12800 & 3200 & $(4032,128)$ & $(4032,128)$ \\
$0<\tau\leq2\delta$
& 25600 & 6400 & $(4032,128)$ & $(4032,128)$ \\
\hline
\end{tabular}
\caption{Numerical grids used for rough-market prices
and hedge sensitivities. For $\alpha<0.6$, all six
resolution parameters in the final row are doubled.}
\label{tab:numerical-grids}
\end{table}
\FloatBarrier

\subsection{Calibration of the classical Heston model}
\label{app:heston-calibration}

At the start of each trading day, we fit the five classical Heston parameters
$\vartheta=(\lambda,\theta,\nu,\rho,V)$ to 90 rough Heston call prices
(15 strikes at each of six maturities). We give each quote equal weight and
minimise the sum of squared price differences normalised by the current spot $S_{t_d}$.
\begin{equation}
\label{eq:heston-calibration-objective}
\min_{\vartheta\in\mathcal B}\;
\frac{1}{2}\sum_{j=1}^{90}
\left(\frac{C_{d,j}^{\mathrm{Hes}}(\vartheta)-C_{d,j}^{\mathrm{market}}}
{S_{t_d}}\right)^2.
\end{equation}
Here $\mathcal B$ denotes the parameter bounds. We use a trust-region reflective
algorithm with an analytic price Jacobian \citep{ColemanLi1996}.
Each subsequent calibration starts from the previous fit on the same path.

\end{document}